\documentclass[sigconf]{acmart}
\AtBeginDocument{%
  }

\usepackage{listings}
\usepackage{enumitem}
\usepackage{multirow}

\copyrightyear{2027}
\acmYear{2027}
\setcopyright{cc}
\setcctype{by}

\acmConference[KDD 2027]
{Proceedings of the 33rd ACM SIGKDD Conference on Knowledge
Discovery and Data Mining V.1}
{August 1--5, 2027}
{San Jose, CA, USA.}

\acmBooktitle{Proceedings of the 33rd ACM SIGKDD Conference
on Knowledge Discovery and Data Mining V.1 (KDD 2027),
August 1--5, 2027, San Jose, CA, USA}

\acmISBN{979-8-4007-3134-1/2027/08}
\acmDOI{10.1145/3862868.3871286}

\lstnewenvironment{cypherpromptbox}
{
  \lstset{
    language=SQL,
    morekeywords={
      MATCH, RETURN, WHERE, WITH, OPTIONAL,
      ORDER, BY, LIMIT, SKIP, COUNT, COLLECT,
      DISTINCT, AS, AND, OR, NOT, IN,
      STARTS, ENDS, CONTAINS
    },
    basicstyle=\ttfamily\scriptsize\color{black},
    keywordstyle=\bfseries\color{black},
    commentstyle=\color{black},
    backgroundcolor=\color{gray!5},
    rulecolor=\color{gray!55},
    frame=single,
    numbers=none,
    breaklines=true,
    breakatwhitespace=true,
    showstringspaces=false,
    keepspaces=true,
    columns=fixed,
    basewidth=0.52em,
    tabsize=2,
    title={Complete Cypher2Text Prompt Template}
  }
}
{}

\begin{document}

\title{Cypher2Text: Schema-Guided Generation with Structural Encoding and Large Language Models}


\author{Sriom Chakrabarti}
\affiliation{%
  \institution{Aalborg University}
  \city{Aalborg}
  \country{Denmark}
}
\email{scha@cs.aau.dk}

\author{Arijit Khan}
\affiliation{%
  \institution{Bowling Green State University}
  \city{Bowling Green}
  \state{Ohio}
  \country{USA}
}
\email{arijitk@bgsu.edu}
\additionalaffiliation{%
  \institution{Aalborg University}
  \city{Aalborg}
  \country{Denmark}
}

\author{Borun Shi}
\affiliation{%
  \institution{Neo4j}
  \city{London}
  \country{United Kingdom}
}
\email{brian.shi@neo4j.com}

\author{Makbule Gulcin Ozsoy}
\affiliation{%
  \institution{Neo4j}
  \city{London}
  \country{United Kingdom}
}
\email{makbule.ozsoy@neo4j.com}

\renewcommand{\shortauthors}{Sriom Chakrabarti et al.}


\begin{abstract}
{\bf Cypher}, Neo4j’s graph query language, represents directed paths, variable-length traversals, and topological constraints that differ fundamentally from SQL. Although Text2Cypher generation has received growing attention, the reverse task, {\bf Cypher2Text}, translating Cypher queries into faithful natural language explanations, remains largely unexplored. We propose {\bf \textsf{CSEncoder}}, a schema-aware retrieval-augmented framework that models Cypher’s structural and directional properties. It integrates semantic embeddings, AST-based shortest-path features, Magnetic Laplacian positional encodings, and an IDF-based rarity-aware bias, combined with structure-aware contrastive fine-tuning, to retrieve structurally aligned Cypher-text exemplars. These examples are used with schema-conditioned chain-of-thought prompting under full, pruned, and no-schema settings. Using a {\bf Round-Trip} evaluation protocol (Cypher $\rightarrow$ Text $\rightarrow$ Cypher), \textsf{CSEncoder} improves Execution Accuracy and Exact Match across benchmark datasets, demonstrating the importance of structure-aware retrieval and schema context for reliable Cypher2Text generation. \textbf{Our code and data are available at 
\url{https://github.com/iamsriom/KDD2027_Cypher2Text}}.

\end{abstract}




\maketitle

\section{Introduction}
\label{sec:intro}

Relational databases have long dominated structured data management, with SQL serving as the primary interface for data retrieval. This central role has driven extensive research on Text2SQL (semantic parsing) \cite{gao2023text, hong2025next, li2024codes} and recently, its inverse task, SQL2Text (query verbalization/ semantic captioning) \cite{chakrabarti2025sql, al2025semantic}, to improve accessibility for non‑technical users. In parallel, graph‑structured data, historically essential for representing social, financial, biological, and other complex networks, has gained renewed prominence in the era of LLMs. Modern knowledge graphs and property graph systems encode multi‑hop relationships and semantic dependencies that relational databases reconstruct only through costly joins, offering LLMs richer contextual signals for advanced reasoning and retrieval‑augmented generation \cite{peng2025graph, jiang2024ragraph, gao2023retrieval}. Consequently, graph query languages, e.g., Cypher from Neo4j have emerged as leading interfaces for querying and interpreting complex graph data. As these systems gain wider adoption, Text2Cypher and Cypher2Text capabilities, i.e., mapping natural language to Cypher and generating natural language explanations of Cypher queries, respectively, are becoming essential for making graph querying and interpretation accessible to non‑expert users.

Although graph data are increasingly adopted, the complexity of Cypher introduces challenges. Unlike SQL's table-oriented structure, Cypher relies on pattern matching semantics defined by variable‑length paths and topological constraints, making it difficult for non‑experts to formulate, interpret, or debug queries. This difficulty is amplified by Cypher’s relative novelty and limited presence in public corpora, which reduces the availability of high‑quality training data. Thus, LLM‑based Text2Cypher and Cypher2Text systems exhibit weaker reliability and a higher risk of hallucination compared to their SQL counterparts. Compounding the issue, LLMs process input as linear token sequences and lack an inherent understanding of graph topology, often misreading edge directionality or fabricating nonexistent relationships \cite{dai2024large}.  These errors produce explanations that may be fluent but are logically inconsistent with the query’s actual execution semantics.

Cypher2Text evaluation is challenging because a query may have many faithful descriptions that differ substantially from the reference. BLEU~\cite{papineni2002bleu} emphasizes surface-level $n$-gram overlap, while BERTScore~\cite{zhang2019bertscore} may not fully capture query logic such as attribute selection, relationship direction, and constraints. A lexically similar but logically incorrect description may therefore outscore a faithful paraphrase. We consequently complement these metrics with semantic judgment and execution-grounded round-trip evaluation. Consider the following example:

\begin{itemize}[leftmargin=*, nosep]
    \item \textbf{Cypher}: \texttt{MATCH (t:Teacher) WHERE t.Classroom = 109 RETURN t.LastName}
    \item \textbf{Ground Truth}: Find the last names of teachers teaching in classroom 109.
    \item \textbf{Correct}: Which instructors have classes in classroom 109, and what are their family names?
    \item \textbf{Incorrect}: Find the first names of teachers teaching in classroom 109.
\end{itemize}

The incorrect prediction differs by only one word but changes the queried attribute, whereas the correct paraphrase has lower lexical overlap. Thus, we complement lexical metrics with semantic judgment and execution-grounded round-trip evaluation.

\begin{figure*}[t]
    \centering
    \includegraphics[width=\textwidth]{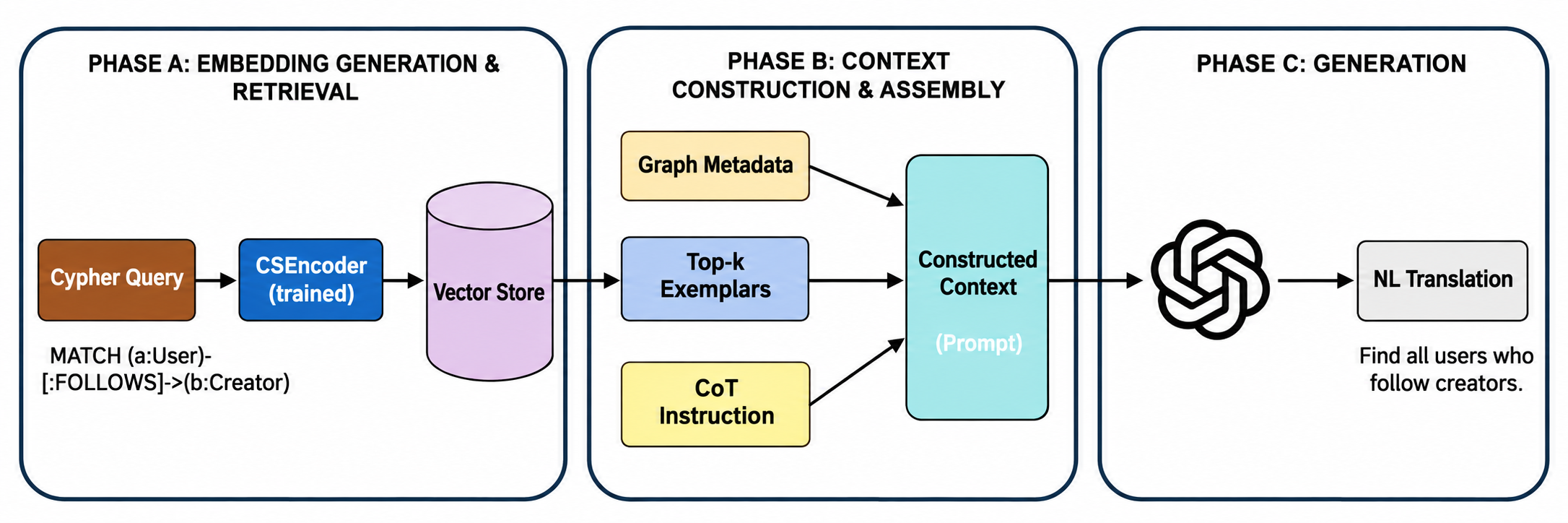}
    \caption{Three-stage \textsf{Cypher2Text} framework: (a) \textsf{CSEncoder} retrieves structurally aligned Cypher-text examples; (b) examples are combined with schema conditions and prompting instructions; and (c) an LLM generates the natural-language explanation.}
    \Description{The pipeline connects three stages:
structure-aware retrieval of Cypher-text exemplars,
construction of a schema-conditioned prompt, and
generation of a natural language explanation by an LLM.}
    \label{fig:overall-architecture}
\end{figure*}

Despite growing interest in Text2Cypher \cite{zhong2025synthet2c, ozsoy2025text2cypher}, the inverse task, Cypher2Text remains largely unexplored. This capability is critical for: (1) {\em Interpretability and Trust}: enabling non‑technical stakeholders to verify that an LLM‑generated query aligns with their intent before execution; (2) {\em Debugging}: helping developers understand complex multi‑hop graph patterns without manually inspecting the Abstract Syntax Tree (AST); (3) {\em Data Augmentation}: mitigating the scarcity of annotated graph query datasets by generating natural language descriptions for large volumes of unlabeled queries; and (4) {\em Developer Productivity}: aligning with studies showing that software developers spend a substantial portion of their time on code comprehension \cite{XBLXHL18}. We study this novel and challenging Cypher2Text problem, addressing the structural mismatch between flat, sequence‑only language models and the directed, hierarchical logic of Cypher queries.

To address the structural misalignment caused by sequence‑only encoders that overlook Cypher’s strict path directionality, 
we introduce the novel {\bf Cypher Structure Encoder (\textsf{CSEncoder})} framework. This model integrates four complementary signals to capture the structural and semantic properties of Cypher queries: (i) sequential semantic embeddings capturing lexical intent; (ii) directed structural features derived from AST‑based shortest‑path distances; (iii) Magnetic Laplacian positional encodings modeling asymmetric relational flow; and (iv) an IDF‑weighted attention mechanism that suppresses common tokens and emphasizes information‑rich entities. 

We also address the challenge of {\em Schema Context}. Unlike relational databases that impose strict tabular schemas, many Labelled Property Graphs (LPG) databases are schema-free, allowing dynamic node labels and improvised relationship properties. Consequently, deriving a comprehensive schema requires scanning the entire graph—a process that is computationally expensive and yields a massive metadata definition. Supplying the full schema to an LLM risks context window overflow and introduces noise, while providing no schema to an LLM introduces hallucination because it then relies on pre-trained parametric knowledge. To address this issue we adopt a {\bf Schema Pruning} strategy \cite{ozsoy2025enhancing} that selects subgraph‑relevant metadata for the query, aiming to balance context sufficiency with noise reduction.

\textbf{Contributions.} To the best of our knowledge, this work is the first to systematically investigate the Cypher2Text generation task. Our main contributions are as follows:

\begin{enumerate}[leftmargin=*]
    \item \textbf{Structure-Aware RAG Framework:} 
    We formulate Cypher2Text and introduce a structure-aware RAG framework that combines dynamically retrieved demonstrations with schema-conditioned prompting.

    \item \textbf{Cypher Structure Encoder (\textsf{CSEncoder}):} We present a novel embedding framework which integrates semantic embeddings, AST shortest-path biases, Magnetic Laplacian positional encodings, and IDF-weighted attention, optimized through structure-aware contrastive pretraining and hard-negative fine-tuning.

    \item \textbf{Schema-Controlled Generation:} 
    We study schema-controlled generation and compare full, pruned, and absent schema contexts.

    \item \textbf{Round-Trip Evaluation Protocol:} 
    We employ an execution-grounded round-trip protocol,
    Cypher$\rightarrow$Text$\rightarrow$Cypher, alongside conventional text and semantic evaluation metrics.

    \item \textbf{Benchmarking:} 
    We evaluate the framework across Neo4j 2024v1 ~\cite{ozsoy2025text2cypher},
    Mind-the-Query ~\cite{chauhan2025mind}, and Cypher-Bench ~\cite{feng2025cypherbench} with multiple LLM backends and representative sequence-to-sequence, fine-tuned ~\cite{ozsoy2025text2cypher}, fixed few-shot, and zero-shot baselines.

\end{enumerate}
Additional related work appears in \hyperref[sec:related]{Appendix~\ref*{sec:related}}.

\section{Methodology}
\label{sec:methodology}
To address Cypher's structural complexity, we propose a retrieval-augmented framework centered on \textsf{CSEncoder} (Figure~\ref{fig:overall-architecture}). It integrates semantic, hierarchical, directional, and IDF-weighted representations to retrieve structurally aligned examples. These examples guide schema-conditioned LLM generation of faithful natural-language descriptions.

\begin{figure*}[t]
    \centering
    \includegraphics[width=\textwidth]{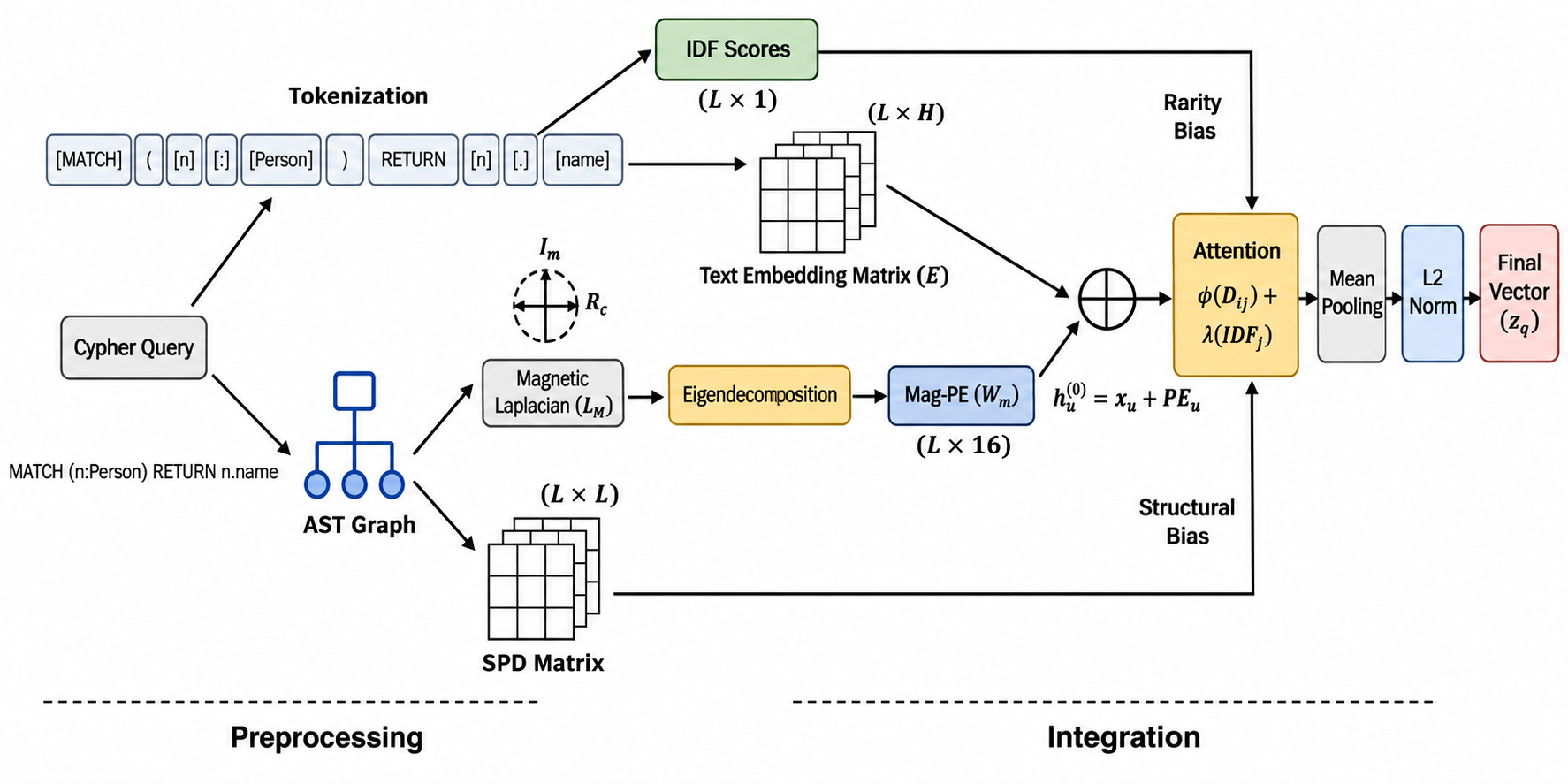}
    \caption{Architecture of the Cypher Structure Encoder (\textsf{CSEncoder}). The model transforms a raw Cypher query into a structure-aware embedding through three stages: (1) \textsf{Preprocessing} produces a token sequence and an AST-derived graph; (2) \textsf{Multi-View Encoding} extracts four complementary signals—lexical semantics (text embeddings), directional flow (Magnetic Laplacian positional encodings), topological distance (SPD matrix), and informational saliency (IDF scores); and (3) \textsf{Feature Integration} fuses these signals via additive input modulation and bias-augmented attention, followed by final pooling.}
    \Description{A Cypher query is converted into tokens
and an AST-derived graph. Semantic and directional
positional features are combined at the input level,
while shortest-path and IDF biases modify Transformer
attention. Mean pooling and normalization produce
the final query embedding.}
    \label{fig:csencoder-architecture}
\end{figure*}

\subsection{Cypher Structure Encoder (\textsf{CSEncoder})}

Traditional RAG systems treat queries as flat token sequences, preserving surface order while overlooking the lexical, hierarchical, and directional structure inherent to graph query languages, which often results in retrieving examples that appear token‑similar yet diverge structurally or semantically. To address this limitation, we introduce the \textbf{Cypher Structure Encoder (\textsf{CSEncoder})}, a hybrid embedding model that fuses complementary structural and semantic signals into a unified dense representation. \textsf{CSEncoder} embeds a Cypher query $q$ into a vector $\mathbf{z}_q \in \mathbb{R}^d$ by jointly capturing its sequential semantics, directed syntactic structure, positional geometry, and rarity‑weighted token importance, ensuring that retrieved examples align with the target query not only in meaning but also in structural and hierarchical form.

\subsubsection{Technical Novelty} 
\label{sec:novelty}

\textsf{CSEncoder} introduces two Cypher-specific representation innovations. First, it applies Magnetic Laplacian positional encoding \cite{geisler2023transformers, huang2025good} to a directed graph combining token order and AST dependencies, capturing asymmetry that sequence and undirected encodings discard.
Second, it fuses lexical, spectral, topological, and rarity-aware signals at the token and attention levels to produce length-normalized embeddings for structure-aware retrieval. The individual components are described next.

\subsubsection{Components} 
\label{sec:components}
We outline the key components of \textsf{CSEncoder} and their integration strategy below, with the full architecture shown in Figure~\ref{fig:csencoder-architecture}.

\noindent \textit{Sequential Semantic Embedding.} 
The query is tokenized into Cypher keywords, identifiers, literals, operators, and punctuation. Learnable token embeddings provide the base lexical representation, which is subsequently augmented with directional positional information. Implementation and training details are given in Appendix~\ref{app:base-encoding} and \ref{sec:training}.

\noindent \textit{Directed Structural Embedding.} We encode a Cypher query's hierarchical structure by constructing its Abstract Syntax Tree (AST) using an ANTLR4‑based parser as the primary mechanism \cite{parr2013definitive}. To maintain robustness in atypical or malformed cases, a lightweight regex‑based fallback is used when full parsing is not feasible \cite{moonen2001generating}.

From the AST, we construct a directed graph $G = (V, E)$:

\begin{itemize}[leftmargin=*]
    \item \textbf{Nodes ($V$):} The nodes correspond to token positions $i \in \{1, \ldots, L\}$, where each node is labeled with its associated token $t_i$.
    \item \textbf{Edges ($E$):} We define two categories of directed edges to capture both linearity and hierarchy:
    \begin{itemize}[leftmargin=*]
        \item \textit{Sequential Edges:} Directed connections $(i, i+1)$ between consecutive tokens to preserve the sequential flow of the query.
        \item \textit{Hierarchical Edges:} AST nodes are mapped to representative token positions using source-span overlap, with directed edges connecting parent and child representatives.

    \end{itemize}
\end{itemize}

The graph structure is encoded through a Shortest-Path-Distance (SPD) matrix $\mathbf{SP} \in \mathbb{R}^{L \times L}$ where:

\begin{equation}
    SP_{ij} = \begin{cases} 
    \text{$\delta$}(i, j) & \text{if a path exists from } i \text{ to } j \\
    \infty & \text{otherwise}
    \end{cases}
    \label{eq:spd_matrix}
\end{equation}

Where $\text{$\delta$}(i, j)$ is the length of the shortest directed path from node $i$ to $j$ in graph $G$. 
This structural encoding captures long-range dependencies often missed by sequential techniques. 

The graph contains no explicit variable definition-to-use edges. Our graph represents token-order and AST-derived dependencies rather than the Cypher pattern graph. Instead, long-range dependencies across clauses such as \texttt{WITH}, \texttt{MATCH}, and \texttt{WHERE} are modeled indirectly through AST-based shortest-path distances and Transformer self-attention, which enables interactions between distant tokens (Appendix~\ref{app:ast-example}). Unreachable token pairs are assigned one more than the maximum finite distance, and distances are capped at 50 before the structural-bias lookup.

\noindent\textit{Magnetic Laplacian Positional Encoding.}
To capture directional dependencies in the token/AST graph, we adopt Magnetic Laplacian positional encodings (Mag-PE) \cite{geisler2023transformers,huang2025good}. Given the directed adjacency matrix $A$, we define the symmetrized adjacency $A_s$ and its degree matrix $D_s$. The unnormalized Magnetic Laplacian is:

\begin{equation}
\label{eq:mag_laplacian}
\begin{aligned}
A_s &= \frac{A+A^\top}{2}, \quad
D_s = \operatorname{diag}(A_s\mathbf{1}),\\
\mathcal{L}^{(\gamma)}
&= D_s-A_s\odot
\exp\left(\mathrm{i}2\pi\gamma(A-A^\top)\right).
\end{aligned}
\end{equation}

Here, $\odot$ denotes element-wise multiplication, $\mathrm{i}$ is the imaginary unit, and $\gamma=0.25$ is the magnetic charge. The resulting operator is Hermitian by construction, with complex phases distinguishing opposite edge orientations.

We compute its $k=8$ smallest-eigenvalue eigenvectors:

\begin{equation}
\label{eq:mag_eigendecomp}
\mathcal{L}^{(\gamma)}\mathbf{v}_r
=\lambda_r\mathbf{v}_r,\quad r=1,\ldots,k.
\end{equation}

To address global phase ambiguity, each eigenvector is rotated so that its largest-magnitude component is real and nonnegative. For repeated eigenvalues, a deterministic basis is selected from the corresponding eigenspace projector. We concatenate the real and imaginary components of the aligned eigenvectors to obtain a 16-dimensional positional encoding per token, zero-padding missing components when the graph has fewer than eight nodes.

These representations encode directional information in the token/AST graph and are projected into the Transformer hidden dimension. They do not explicitly model variable definition-use links or the Cypher pattern graph.

\noindent \textit{IDF-Weighted Structural Attention.} In the context of graph query language representation learning, some tokens possess crucial information that is important for machine translation tasks, whereas other common tokens do not add any value. Syntactic keywords such as \texttt{MATCH} and \texttt{WHERE} are present across the corpus, serving as low-information tokens, whereas schema-specific identifiers, such as property keys (e.g., \texttt{is\_fraudulent}) or relationship types are rare and highly discriminative. Standard Transformer self-attention mechanisms, which calculate affinity solely via pairwise dot products, treat these token classes uniformly, allowing high-frequency irrelevant syntax to dilute the semantic signals necessary for accurate structural retrieval. To alleviate this, we propose an IDF-Weighted Structural Attention mechanism that explicitly re-weights attention scores based on both topological proximity and IDF-based information rarity.

Let $\delta_{ij}$ denote the shortest-path distance between token $i$ and $j$ in the directed graph $G$ constructed from the AST. We modify the self-attention formulation to include two additive inductive biases:

\begin{equation}
\label{eq:idf_attention}
\text{Attn}_{ij} =
\text{softmax}\!\left(
\frac{\mathbf{q}_i \mathbf{k}_j^{\top}}{\sqrt{d_k}}
+ \underbrace{\phi(\delta_{ij})}_{\text{Structural Bias}}
+ \underbrace{\lambda \, \text{IDF}_j}_{\text{Rarity Bias}}
\right)
\end{equation}
where $\mathbf{q}_i, \mathbf{k}_j$ are query and key vectors. The term $\phi(\delta_{ij})$ is a learnable scalar embedding that encodes the discrete graph distance, allowing the model to capture the hierarchical locality in the AST by prioritizing structurally close neighbors. The rarity bias $\lambda\text{IDF}_j$ acts as a key-specific prior, increasing attention to informative tokens. The query-side term $\lambda\text{IDF}_i$ cancels under row-wise softmax.

\noindent\textit{Components Integration.} \textsf{CSEncoder} integrates all four complementary signals through an effective fusion strategy that preserves the role of each component while maintaining architectural simplicity. These features are integrated into the Transformer architecture at two distinct stages:

\begin{enumerate}[leftmargin=*]
\item \textbf{Input-Level Fusion (Directional \& Lexical).} 
The initial representation of each token integrates lexical semantics with directional geometric context. For each token $u$, we combine its learned semantic embedding $\mathbf{x}_u$ with its projected Magnetic Laplacian positional encoding $\mathbf{PE}_u$ via element-wise addition:

\begin{equation}
\mathbf{h}^{(0)}_u = \mathbf{x}_u + W_{\text{PE}} \, \mathbf{PE}_u 
\end{equation}

This fusion ensures that each token is initialized with both semantic meaning and position in the directed query structure.

\item \textbf{Attention-Level Fusion (Topological \& Informational).} 
Within each self-attention layer, structural and rarity signals are injected directly into the attention computation. 
Specifically, the attention scores follow the formulation in Eq.~\ref{eq:idf_attention}, where AST-based structural bias and IDF-based rarity bias are integrated into the dot-product similarity to jointly encode topological relevance and informational salience.

This composite scoring function encourages the model to prioritize interactions that are simultaneously semantically meaningful, structurally plausible, and information-rich, while reducing the influence of frequent but uninformative syntax tokens.
\end{enumerate}

\noindent \textit{Global Embedding Generation.}
To obtain the final fixed-size representation $\mathbf{z}_q$ for dense retrieval, we aggregate the refined hidden states $\mathbf{H}^{(L)}$ from the last encoder layer. Mean pooling is applied over all valid (non-padding) tokens, followed by L2 normalization. Mean pooling provides a stable, permutation-invariant aggregation over contextualized token representations, ensuring that all query components contribute to the global embedding. Unlike a dedicated \texttt{[CLS]} token (not used in our setting), mean pooling naturally supports variable-length queries and aligns well with our contrastive training objective for similarity-based retrieval:
\begin{equation}
\mathbf{z}_q = \text{Normalize}\!\left( \frac{1}{|q|} \sum_{u \in q} \mathbf{h}^{(L)}_u \right).
\end{equation}
The resulting embedding provides a compact yet expressive summary of the query, jointly capturing its semantic intent, structural organization, and directional execution logic, which enables reliable similarity-based retrieval in our RAG framework.

We analyze the time complexity of \textsf{CSEncoder} in Appendix~\ref{sec:time_complexity}.

\subsubsection{Structure-Aware Contrastive Training}
\label{sec:contrastive-training}
We train \textsf{CSEncoder} in two stages. First, contrastive pretraining uses variable-renamed Cypher queries as positives and in-batch negatives with InfoNCE loss. Next, BM25 and \texttt{all-mpnet-base-v2}\cite{song2020mpnet} retrieve candidate training queries, from which structurally compatible positives and hard negatives are mined based on relationship directionality, path structure, and operators. The pretrained encoder is then fine-tuned using weighted multi-positive, hard-negative InfoNCE without in-batch negatives. This explicitly encourages discrimination between structurally compatible and incompatible queries. Further details are provided in Appendix~\ref{sec:training}.

\subsection{Top-$k$ Example Retrieval}
\label{sec:retrieval}
Following structural encoding using the fine-tuned \textsf{CSEncoder}, we retrieve the $k=5$ training queries whose L2-normalized embeddings have the highest cosine similarity to the target query. Their paired natural-language descriptions are inserted as dynamically selected few-shot demonstrations into the schema-conditioned prompt. Because retrieval uses both structural and semantic signals, the selected examples tend to align with the target query in traversal depth, filtering logic, and aggregation structure rather than only surface-level token overlap. Complete retrieval, indexing, and context-construction details are provided in Appendix~\ref{app:retrieval-details}.

\subsection{Schema-Conditioned Prompting}
\label{sec:prompting}

For each target query, we construct a schema-conditioned few-shot prompt containing four elements: (i) instructions to internally inspect the graph pattern, traversal direction, predicates, aggregations, and
inter-clause data flow; (ii) either no schema, the full database schema, or a query-relevant pruned schema~\cite{ozsoy2025enhancing};
(iii) the top-$k$ Cypher--text demonstrations retrieved by
\textsf{CSEncoder}; and (iv) the target Cypher query.

The retrieved demonstrations provide structurally aligned examples and domain terminology, while the schema context constrains valid node labels, relationship types, directions, and properties. The model is required to return only one fluent natural-language question without
exposing intermediate reasoning. The complete prompt is provided in Appendix~\ref{app:prompt-template}.

\section{Experimental Results}

We empirically investigate three research questions. \textbf{RQ1:} Does structure‑aware retrieval using \textsf{CSEncoder} enable LLMs to generate faithful intermediate natural language descriptions of Cypher queries across datasets and LLM backends?
\textbf{RQ2:} Do improvements in intermediate Cypher $\rightarrow$ Text quality translate into end‑to‑end gains in executable query recovery under a round‑trip Cypher $\rightarrow$ Text $\rightarrow$ Cypher evaluation?
\textbf{RQ3:} How does the level of schema exposure (no schema, pruned schema, full schema) affect semantic fidelity and execution accuracy in Cypher2Text generation?

\subsection{Experimental Setup}

\noindent\textbf{Datasets.} 
We evaluate our Cypher2Text framework on three complementary benchmarks derived from Text2Cypher datasets, using a query inversion technique. The Cypher query is used as an input and its associated gold standard description serves as the reference. 

\noindent\textit{Neo4j Text2Cypher (2024v1).}
Our primary benchmark is the Neo4j Text2Cypher 2024v1 dataset \cite{ozsoy2025text2cypher}, which contains 44,387 natural language-Cypher pairs spanning 12 heterogeneous graph schemas (e.g., \texttt{northwind}, \texttt{movies}, \texttt{FinCEN}).
We follow the canonical split provided by the dataset authors to ensure reproducibility, using 39,554 instances for training and 4,833 instances for evaluation. 

\noindent\textit{Mind-the-Query.}
We further evaluate our model on the manually validated subsets of the Mind-the-Query dataset \cite{chauhan2025mind}. We use the official train-test split provided by the authors, consisting of 4,254 training instances and 1,829 test instances. We focus on the manually validated portion to ensure trustworthiness and semantic correctness of the evaluated queries. The dataset spans multiple graph domains, including \texttt{bloom}, \texttt{covid}, \texttt{entity-resolution}, \texttt{healthcare}, and \texttt{women-world-cup}. Each subset is schema-aware and accompanied by its corresponding Neo4j database and schema definitions. 

\noindent\textit{Cypher-Bench.} We use Cypher-Bench \cite{feng2025cypherbench}, a recent execution-focused Text2Cypher benchmark designed for precise evaluation over full graph databases. The dataset consists of 8,530 training queries and 2,348 test queries, spanning multiple graph domains.

\noindent\textbf{Baselines.}
We compare \textsf{CSEncoder} against six baselines spanning generation and retrieval methods.

(i) An \emph{encoder-decoder baseline} uses sequence-to-sequence models (BART \cite{lewis2020bart}) to translate Cypher into natural language by treating queries as flat token sequences, without exploiting graph structure, AST, or retrieval-based demonstrations. 
(ii) A \emph{fine-tuned LLM baseline} uses {\em Neo4j’s Gemma-2-9B model}, fine-tuned for Text2Cypher, and adapted to Cypher2Text having pruned schema context, but without structural encodings or few-shot retrieval. 
(iii) A \emph{vanilla LLM} relies on {\em GPT-4o-mini} in a zero-shot setting, with no schema, retrieval, or task-specific detailed instruction.
(iv)  A \emph{fixed few-shot baseline} uses {\em GPT-4o-mini} with the same pruned schema and Chain-of-Thought instructions as \textsf{CSEncoder}, but replaces structure-aware retrieval with five static Cypher and NL exemplars identical across all test queries. This configuration isolates the contribution of structural retrieval from the prompting strategy, directly addressing the 
question of whether \textsf{CSEncoder}'s gains arise from retrieval or from schema and CoT context alone.
(v) A \emph{lexical retrieval baseline} employs BM25 to retrieve query-relevant demonstrations.
(vi) A \emph{dense retrieval baseline} uses fine-tuned RoBERTa \cite{liu2019roberta} with positive and hard-negative training examples.

BM25, fine-tuned RoBERTa, and fine-tuned \textsf{CSEncoder} share the same training corpus, number of demonstrations ($k=5$), pruned schema, prompt, GPT-4o-mini generator, and decoding settings, isolating the retrieval method as the experimental variable in the main baseline comparison.

\noindent\textbf{Evaluation Metrics.}
For Cypher2Text, we report BLEU-4 \cite{papineni2002bleu}, BERTScore (F1) \cite{zhang2019bertscore}, and an LLM-as-judge (Claude 3.5 Haiku \cite{anthropic_claude35_haiku_2024}) accuracy to assess both surface-level and semantic quality.

For Cypher $\rightarrow$ Text $\rightarrow$ Cypher round-trip evaluation, we use GPT-4o-mini as the default reconstructor to generate the corresponding Cypher queries from natural-language descriptions. Next, we measure Exact Match (normalized) against the original Cypher query and Execution Accuracy by running generated and gold queries on the corresponding Neo4j databases and comparing execution outcomes according to the dataset-specific evaluation protocols (details in Appendix \ref{sec:metrics}). For Neo4j 2024v1, EA is computed over 2,471/4,833 queries due to unavailable graph databases for the remaining queries. For Mind-the-Query and Cypher-Bench, EA uses all 1,829 and 2,348 test queries, respectively.

It is important to note that EA and EM measure a two-stage round-trip proxy and accumulate errors from both the  Cypher$\rightarrow$Text and Text$\rightarrow$Cypher stages; they should be interpreted alongside Cypher$\rightarrow$Text quality  metrics (BLEU-4, BERTScore, LLM-as-Judge) as complementary indicators of system performance rather than standalone measures of practical utility.

\noindent\textbf{Parameters.}
Sequence-to-sequence baselines are trained for up to 10 epochs with beam search decoding and a maximum sequence length of 128 tokens. LLM-based baselines use low-temperature (0.1–0.5) decoding with generation limits of 400 tokens. The main Cypher2Text experiments employ fine-tuned \textsf{CSEncoder} with L2-normalized embeddings and cosine similarity-based Top-5 exemplar retrieval. Unless otherwise specified, we use pruned schema context.

\noindent\textbf{Systems.}
All experiments are conducted on a Linux server running Ubuntu 22.04, with 40 core AMD EPYC-Rome Processor having 2.99 GHz frequency, 128GB RAM, and NVIDIA GPU (40GB VRAM). 
For round-trip execution accuracy evaluation, we use the corresponding Neo4j database instances and dataset-specific evaluation protocols, applied consistently within each experimental comparison.

\subsection{Comparison with Baselines}

\begin{table}[t]
\centering
\scriptsize
\setlength{\tabcolsep}{5pt}
\renewcommand{\arraystretch}{1.08}

\caption{Comparison of \textsf{CSEncoder} against generation (BART, Gemma-2-9B, vanilla LLM, fixed few-shot) and retrieval (fine-tuned RoBERTa, BM25) baselines on Neo4j 2024v1. Cypher$\rightarrow$Text performance is evaluated using BLEU-4, BERTScore, and LLM-as-Judge accuracy, while round-trip Cypher$\rightarrow$Text$\rightarrow$Cypher performance is measured using Exact Match (EM) and Execution Accuracy (EA).}
\label{tab:comparison_baselines}

\resizebox{\columnwidth}{!}{%
\begin{tabular}{lccc}
\toprule
\multicolumn{4}{c}{\textbf{Cypher $\rightarrow$ Text}} \\
\midrule
\textbf{Model} & \textbf{BLEU-4}
& \textbf{BERTScore} & \textbf{LLM-as-Judge} \\
\midrule
\textbf{\textsf{CSEncoder} (Fine-tuned)}
& \textbf{0.5401} & \textbf{0.8983}
& \textbf{4444 (91.95\%)} \\
RoBERTa (Fine-tuned)
& 0.5131 & 0.8891 & 4318 (89.34\%) \\
BM25
& 0.4938 & 0.8864 & 4276 (88.48\%) \\
BART (Seq2Seq)
& 0.1722 & 0.7206 & 1105 (22.86\%) \\
Gemma-2-9B (Fine-tuned)
& 0.0994 & 0.7222 & 2583 (53.45\%) \\
GPT-4o-mini (Vanilla)
& 0.0936 & 0.7190 & 3766 (77.92\%) \\
GPT-4o-mini (Fixed Few-Shot)
& 0.2433 & 0.7905 & 3902 (80.74\%) \\
\midrule
\multicolumn{4}{c}{\textbf{Cypher $\rightarrow$ Text $\rightarrow$ Cypher}} \\
\midrule
\textbf{Model} & \textbf{EM} & \textbf{EA} & \\
\cmidrule(lr){1-3}
\textbf{\textsf{CSEncoder} (Fine-tuned)}
& 280 (5.79\%) & \textbf{527 (21.33\%)} & \\
RoBERTa (Fine-tuned)
& 266 (5.50\%) & 515 (20.84\%) & \\
BM25
& 259 (5.36\%) & 505 (20.44\%) & \\
BART (Seq2Seq)
& 45 (0.93\%) & 198 (8.01\%) & \\
Gemma-2-9B (Fine-tuned)
& 201 (4.16\%) & 407 (16.47\%) & \\
GPT-4o-mini (Vanilla)
& 128 (2.65\%) & 328 (13.27\%) & \\
GPT-4o-mini (Fixed Few-Shot)
& \textbf{293 (6.06\%)} & 436 (17.64\%) & \\
\cmidrule(lr){1-3}
\end{tabular}%
}
\end{table}

We compare \textsf{CSEncoder} against six baselines, including sequence-to-sequence, fine-tuned LLM, vanilla LLM, fixed few-shot, lexical (BM25), and dense retrieval (fine-tuned RoBERTa) methods. As shown in Table~\ref{tab:comparison_baselines}, \textsf{CSEncoder} achieves the highest BLEU-4 (0.5401), BERTScore (0.8983), LLM-as-Judge accuracy (91.95\%), and EA (21.33\%). Under identical retrieval and generation settings, it outperforms RoBERTa (20.84\% EA) and BM25 (20.44\% EA), demonstrating the benefit of Cypher-aware structural representations. The fixed few-shot baseline achieves the highest EM (6.06\%),
while \textsf{CSEncoder} improves EA by 3.68 percentage points over fixed few-shot prompting (21.33\% vs.\ 17.64\%).

\subsection{CSEncoder across LLMs and Datasets}
We evaluate \textsf{CSEncoder} across multiple LLMs and three benchmark datasets, assessing both \emph{intermediate effectiveness} (Cypher$\rightarrow$Text) in Table \ref{tab:csencoder_cypher2text} and \emph{round‑trip performance} (Cypher$\rightarrow$Text$\rightarrow$Cypher) in Table \ref{tab:csencoder_text2cypher}. Across most settings, GPT-4o-mini achieves the highest BLEU-4, BERTScore, and LLM-as-Judge accuracy. These gains also translate into stronger round-trip Cypher$\rightarrow$Text$\rightarrow$Cypher Exact Match and Execution Accuracy. These results demonstrate the effectiveness of \textsf{CSEncoder} across multiple LLM backends, demonstrating the value of structure-aware retrieval for end-to-end query understanding.

\begin{table}[t]
\centering
\scriptsize
\setlength{\tabcolsep}{5pt}
\renewcommand{\arraystretch}{1.08}
\caption{Cypher$\rightarrow$Text generation using fine-tuned \textsf{CSEncoder} with cosine Top-5 retrieval and pruned schema across three benchmarks: Neo4j 2024v1 (4,833 queries), Mind-the-Query (1,829 queries), and Cypher-Bench (2,348 queries). We report BLEU-4, BERTScore, and LLM-as-Judge accuracy
across four LLM backends.}
\label{tab:csencoder_cypher2text}
\resizebox{\columnwidth}{!}{%
\begin{tabular}{llccc}
\toprule
\textbf{Dataset} & \textbf{Model} & \textbf{BLEU-4} & \textbf{BERTScore} & \textbf{LLM-as-Judge} \\
\midrule
\multirow{4}{*}{\textbf{Neo4j 2024v1}}
& CodeLLaMA (7B) & 0.4746 & 0.8722 & 4152 (85.91\%) \\
& Mistral (7B)   & 0.3110 & 0.8382 & 4162 (86.12\%) \\
& LLaMA (3.1-8B) & 0.4637 & 0.8733 & 4283 (88.62\%) \\
& GPT-4o-mini    & \textbf{0.5401} & \textbf{0.8983}
                 & \textbf{4444 (91.95\%)} \\
\midrule
\multirow{4}{*}{\textbf{Mind-the-Query}}
& CodeLLaMA (7B) & 0.3679 & 0.8245 & 1508 (82.45\%) \\
& Mistral (7B)   & 0.3350 & 0.8295 & 1618 (88.46\%) \\
& LLaMA (3.1-8B) & 0.4101 & 0.8407 & 1664 (90.98\%) \\
& GPT-4o-mini    & \textbf{0.4442} & \textbf{0.8668}
                 & \textbf{1710 (93.49\%)} \\
\midrule
\multirow{4}{*}{\textbf{Cypher-Bench}}
& CodeLLaMA (7B) & 0.4707 & 0.8892 & 1714 (73.00\%) \\
& Mistral (7B)   & 0.3754 & 0.8666 & 1593 (67.84\%) \\
& LLaMA (3.1-8B) & 0.5109 & 0.9017 & 1829 (77.90\%) \\
& GPT-4o-mini    & \textbf{0.5326} & \textbf{0.9103}
                 & \textbf{1973 (84.03\%)} \\
\bottomrule
\end{tabular}%
}
\end{table}

\begin{table}[t]
\centering
\scriptsize
\setlength{\tabcolsep}{5pt}
\renewcommand{\arraystretch}{1.08}
\caption{Round-trip Cypher$\rightarrow$Text$\rightarrow$Cypher performance across LLM backends with pruned schema. We report Exact Match (EM) and Execution Accuracy (EA). EA denominators are 2,471 (Neo4j), 1,829 (Mind-the-Query), and 2,348 (Cypher-Bench). GPT-4o-mini is used as the reconstructor.}
\label{tab:csencoder_text2cypher}
\resizebox{\columnwidth}{!}{%
\begin{tabular}{llcc}
\toprule
\textbf{Dataset} & \textbf{Model} & \textbf{EM} & \textbf{EA} \\
\midrule
\multirow{4}{*}{\textbf{Neo4j 2024v1}}
& CodeLLaMA (7B) & 235 (4.86\%) & 494 (19.99\%) \\
& Mistral (7B)   & 233 (4.82\%) & 491 (19.87\%) \\
& LLaMA (3.1-8B) & 234 (4.84\%) & 516 (20.88\%) \\
& GPT-4o-mini    & \textbf{280 (5.79\%)}
                 & \textbf{527 (21.33\%)} \\
\midrule
\multirow{4}{*}{\textbf{Mind-the-Query}}
& CodeLLaMA (7B) & 12 (0.66\%) & 323 (17.66\%) \\
& Mistral (7B)   & \textbf{16 (0.87\%)} & 333 (18.21\%) \\
& LLaMA (3.1-8B) & 9 (0.49\%)  & 322 (17.61\%) \\
& GPT-4o-mini    & 15 (0.82\%) & \textbf{342 (18.70\%)} \\
\midrule
\multirow{4}{*}{\textbf{Cypher-Bench}}
& CodeLLaMA (7B) & 184 (7.84\%) & 475 (20.23\%) \\
& Mistral (7B)   & 137 (5.83\%) & 432 (18.40\%) \\
& LLaMA (3.1-8B) & 167 (7.11\%) & 458 (19.51\%) \\
& GPT-4o-mini    & \textbf{198 (8.43\%)}
                 & \textbf{558 (23.76\%)} \\
\bottomrule
\end{tabular}%
}
\end{table}

\begin{table}[t]
\centering
\scriptsize
\setlength{\tabcolsep}{4pt}
\renewcommand{\arraystretch}{1.08}
\caption{Three human annotators (HA1, HA2, HA3) and LLM-as-a-Judge evaluation of \textsf{CSEncoder}.
Each entry reports the number and percentage of translations judged correct.}
\label{tab:human_evaluation}
\resizebox{\columnwidth}{!}{%
\begin{tabular}{lccccc}
\toprule
\textbf{Dataset}
& \textbf{\# Queries}
& \textbf{HA1}
& \textbf{HA2}
& \textbf{HA3}
& \textbf{LLM Judge} \\
\midrule
Neo4j 2024v1
& 100
& 87 (87.00\%)
& 88 (88.00\%)
& 73 (73.00\%)
& 86 (86.00\%) \\
Mind-the-Query
& 25
& 23 (92.00\%)
& 19 (76.00\%)
& 22 (88.00\%)
& 20 (80.00\%) \\
Cypher-Bench
& 25
& 22 (88.00\%)
& 21 (84.00\%)
& 22 (88.00\%)
& 23 (92.00\%) \\
\midrule
\textbf{Overall}
& \textbf{150}
& \textbf{132 (88.00\%)}
& \textbf{128 (85.33\%)}
& \textbf{117 (78.00\%)}
& \textbf{129 (86.00\%)} \\
\bottomrule
\end{tabular}%
}
\end{table}

\subsubsection{Human Evaluation}
\label{sec:human_evaluation}

We complement the automatic evaluation with a human evaluation of 150 sampled queries: 100 from Neo4j 2024v1, 25 from Mind-the-Query, and 25 from Cypher-Bench. Three Cypher language expert human annotators (HA1, HA2, and HA3)--employed at Neo4j--independently evaluated whether each generated description accurately represented its corresponding Cypher query. Table~\ref{tab:human_evaluation} shows that HA1, HA2, and HA3 judged 88.00\%, 85.33\%, and 78.00\% of the translations as correct, respectively. The LLM-as-a-Judge reported an overall correctness rate of 86.00\%, which is close to the results of HA1 and HA2.

\paragraph{Paired Human Evaluation.}
We conduct an additional paired human evaluation using a separate set of 150 queries (100 Neo4j, 25 Cypher-Bench, and 25 Mind-the-Query), distinct from those used in the preceding human evaluation. We compare \textsf{CSEncoder} with fine-tuned RoBERTa across diverse domains and Cypher constructs. The datasets collectively cover domains including geography, movies, sports, finance, healthcare, and crime. For each query, both outputs are presented in randomized, blinded A/B order. Three Neo4j experts independently assess their semantic correctness using binary judgments (correct/incorrect).

\begin{table}[t]
\centering
\scriptsize
\vspace{-1mm}
\setlength{\tabcolsep}{3pt}
\caption{Paired expert evaluation of fine-tuned
\textsf{CSEncoder} and RoBERTa. Entries denote correct judgments (CSEncoder/RoBERTa). Overall accuracy is computed over 450 judgments per model (150 queries $\times$ 3 annotators).}
\label{tab:paired_human_evaluation}
\resizebox{\columnwidth}{!}{%
\begin{tabular}{lcccc}
\toprule
& Neo4j & Cypher-Bench & Mind-the-Query & Total \\
Annotator & (100) & (25) & (25) & (150) \\
\midrule
HA1 & 84/76 & 19/17 & 14/18 & 117/111 \\
HA2 & 98/98 & 18/17 & 19/21 & 135/136 \\
HA3 & 100/98 & 22/18 & 22/21 & 144/137 \\
\midrule
\textbf{Overall} & 282/272 & 59/52 & 55/60
& \textbf{396/384} \\
\textbf{Correct (\%)} & 94.00/90.67
& 78.67/69.33 & 73.33/80.00
& \textbf{88.00/85.33} \\
\bottomrule
\end{tabular}%
}
\vspace{-6.5mm}
\end{table}

\textsf{CSEncoder} achieves 88.00\% correctness (396/450), compared with 85.33\% (384/450) for RoBERTa, an improvement of 2.67 percentage points. Evaluators also found CSEncoder outputs to be more natural, precise, correct, and fluent for human understanding, which is the primary objective of our research.

\paragraph{Case Study: Human--LLM Disagreement.}
Consider the following example:

\noindent\textbf{Cypher query:}
\begin{verbatim}
MATCH (n:Person)<-[r0:foundedBy]-(m0:Company),
      (n:Person)<-[r1:hasBoardMember]-(m0:Company)
WITH DISTINCT n
WHERE n.date_of_death > date('1940-05-05')
RETURN n.name
\end{verbatim}

\noindent\textbf{Reference description:}
\emph{What are the names of individuals who passed away after May 5, 1940, and who both founded and served on the board of a company?}

\noindent\textbf{Generated description:}
\emph{Which individuals founded companies and also served as board members, but only include those who were alive after May 5, 1940?}

\noindent\textbf{Judgments:}
HA1 assigned a score of 0, HA2 assigned a score of 1, and the LLM-as-a-Judge assigned a score of 0.

\noindent\textbf{Observation.}
The disagreement mainly arises from the interpretation of
``alive after May 5, 1940.'' The Cypher predicate
\texttt{n.date\_of\_death > date('1940-05-05')} specifically selects individuals with a recorded death date after the given date. In contrast, the phrase ``alive after'' can also be interpreted as including individuals who are currently alive or whose date of death is unavailable. Such individuals are not
selected by the Cypher query because comparisons involving a missing \texttt{date\_of\_death} value do not satisfy the predicate. Moreover, the repeated company variable \texttt{m0} requires the person to have founded and served on the board of the same company, whereas the generated description does not state this constraint explicitly. HA2 appears to have accepted the description based on its general intended meaning, while HA1 and the LLM judge applied a stricter interpretation of the temporal and structural constraints. This example illustrates that evaluator disagreement can arise when a translation is plausible in natural language but is less precise than the corresponding Cypher query.

\subsubsection{Complexity-Stratified Analysis} 
To further validate \textsf{CSEncoder} across the full spectrum of Cypher 
structural complexity, we conduct a fine-grained breakdown of round-trip performance on the Neo4j 2024v1 benchmark, stratified by path length, \texttt{WITH} clause usage, and subquery construct type. 
Table~\ref{tab:complexity} reports Exact Match (EM) and Execution Accuracy (EA) across each category.

\begin{table}[h]
\centering
\caption{Complexity-stratified round-trip performance (Cypher$\to$Text$\to$Cypher) 
on Neo4j 2024v1 using \textsf{CSEncoder} (GPT-4o-mini). EA is computed over 
executable rows only.}
\label{tab:complexity}
\resizebox{\columnwidth}{!}{%
\begin{tabular}{llrrrr}
\toprule
\textbf{Category} & \textbf{Subset} & \textbf{Total}
& \textbf{EM} & \textbf{Exec.} & \textbf{EA} \\
\midrule
\multirow{4}{*}{Path Length}
  & Zero-hop & 2,059 & 213 (10.34\%) & 727   & 221 (30.40\%) \\
  & One-hop  & 1,987 & 49  (2.47\%)  & 1,296 & 236 (18.21\%) \\
  & Two-hop  & 446   & 18  (4.04\%)  & 361   & 65  (18.01\%) \\
  & Many-hop & 341   & 0   (0.00\%)  & 87    & 5   (5.75\%) \\
\midrule
\multirow{2}{*}{\texttt{WITH} Clause}
  & Absent   & 3,669 & 270 (7.36\%)  & 1,723 & 434 (25.19\%) \\
  & Present  & 1,164 & 10  (0.86\%)  & 748   & 93  (12.43\%) \\
\midrule
\multirow{2}{*}{Subquery Block}
  & Absent   & 4,755 & 280 (5.89\%)  & 2,406 & 516 (21.45\%) \\
  & Present  & 78    & 0   (0.00\%)  & 65    & 11  (16.92\%) \\
\bottomrule
\end{tabular}%
}
\end{table}

{
\noindent\textbf{Path length.} EA remains competitive across zero-hop  (30.40\%), one-hop (18.21\%), and two-hop (18.01\%) queries, with a steeper decline at many-hop (5.75\%). This degradation is expected: many-hop queries involve variable-length traversals (e.g., \texttt{[:HAS\_SUBSIDIARY*1..3]}) and multi-pattern \texttt{MATCH} chains where minor label or direction errors compound across hops. The comparable estimated EA for one- and two-hop queries suggests that these traversal patterns are less challenging than many-hop queries.

\noindent\textbf{\texttt{WITH} clauses.} EM collapses from 7.36\% to 0.86\% when \texttt{WITH} is present, while EA falls from 25.19\% to 12.43\%. This pattern is consistent with known multi-stage pipeline generation difficulty: models tend to flatten sequential \texttt{WITH} logic into single \texttt{MATCH} patterns or relocate \texttt{ORDER BY}/\texttt{LIMIT} incorrectly (e.g., merging \texttt{VIP} and \texttt{MODERATOR} sub-patterns into one comma-separated clause). That EA remains at 12.43\% under these conditions demonstrates that the generated descriptions preserve sufficient semantic structure for partial reconstruction.

\noindent\textbf{Subquery constructs.} Queries containing 
\texttt{EXISTS~\{\}}, \texttt{COUNT~\{\}}, or \texttt{CALL~\{\}} blocks achieve 16.92\% EA, compared to 21.45\% on subquery-free queries. A common failure mode is the flattening of \texttt{COUNT\{(u)-[:FOLLOWS]->(:User)\}} into a simple node-property lookup (e.g., \texttt{u.followers}), bypassing the subquery entirely. Nevertheless, the non-trivial EA confirms that \textsf{CSEncoder}'s structural grounding provides a meaningful signal even for these syntactically demanding patterns. Taken together, these estimates illustrate the potential impact of structural complexity on round-trip query reconstruction.
}

\noindent\textbf{Failure Case Analysis.} 
To characterize the $\approx$79\% of eligible queries that fail round-trip EA on Neo4j 2024v1, we examine errors: the majority are non-semantic: 63.52\% involve extra attributes, 66.17\% missing attributes, and 25.86\% syntactic variation in the reconstructed query (categories are not mutually exclusive; a single failure may exhibit multiple error types). As illustrated below, the NL description can correctly capture the query intent even when the reconstructed Cypher produces different execution results under the strict EA criterion.

\smallskip
\noindent\textbf{Non-semantic failure:}\\
\textit{Gold:} \texttt{MATCH (p:Person) RETURN p.age}\\
\textit{NL:} ``What is the age of each person?''\\
\textit{Reconstructed:} \texttt{MATCH (p:Person) RETURN p.age, p.name}

\smallskip
\noindent\textbf{Semantic failure:}\\
\textit{Gold:} \texttt{MATCH (a:User)-[:FOLLOWS]->(b:Creator) RETURN b.name}\\
\textit{NL:} ``Find creators who follow users.''\\
\textit{Reconstructed:} \texttt{MATCH (b:Creator)-[:FOLLOWS]->(a:User) RETURN b.name}

\smallskip
\noindent Genuinely semantic failures, where the NL misrepresents query logic (e.g., reversed edge direction, wrong predicate), account for the remaining minority. These results suggest that EA underestimates practical utility due to its sensitivity to non-semantic surface variation and that generated descriptions remain largely useful for human consumption even when they fail the round-trip test.

\subsubsection{Generalization to Unseen Schemas}
\label{sec:unseen_schemas}

We further evaluate generalization of \textbf{CSEncoder} on \texttt{ServiceNow-AI/SynthCypher}~\cite{tiwari2025autocypher} without additional training on the target dataset. The 500 test queries span 142 schemas, while the retrieval corpus contains 25,828 queries from 528 schemas, with no schema-name overlap. As shown in Table~\ref{tab:unseen_schemas}, \textsf{CSEncoder} outperforms RoBERTa and BM25 across all three metrics. These results demonstrate generalization to unseen schema identifiers.

\begin{table}[t]
\centering
\scriptsize
\setlength{\tabcolsep}{5pt}
\renewcommand{\arraystretch}{1.08}
\caption{Generalization on ServiceNow-AI/SynthCypher (500 test queries). Retrieval and test schemas have no schema-name overlap.}
\label{tab:unseen_schemas}
\vspace{-3mm}
\resizebox{\columnwidth}{!}{%
\begin{tabular}{lccc}
\toprule
\textbf{Method} & \textbf{BLEU-4}
& \textbf{BERTScore} & \textbf{LLM-as-Judge} \\
\midrule
\textbf{\textsf{CSEncoder} (Fine-tuned)}
& \textbf{0.2173} & \textbf{0.8009}
& \textbf{423/500 (84.6\%)} \\
RoBERTa (Fine-tuned)
& 0.1952 & 0.7919 & 419/500 (83.8\%) \\
BM25
& 0.2141 & 0.7973 & 419/500 (83.8\%) \\
\bottomrule
\end{tabular}%
}
\vspace{-4mm}
\end{table}

\subsection{Ablation Study: CSEncoder Components}
\label{sec:component_ablation}

We perform a component-wise ablation study of Magnetic PE, AST shortest-path distance (SPD), and IDF-based attention, independently training each variant under identical settings with seeds 42, 43, and 44. Table~\ref{tab:component_ablation} shows that: Magnetic PE improves direction-sensitive retrieval and discrimination of reversed relationships; SPD improves retrieval for multi-hop queries; and IDF improves recall of infrequent schema elements. These results isolate the intended contribution of each structural signal.

\begin{table}[t]
\centering
\scriptsize
\setlength{\tabcolsep}{5pt}
\renewcommand{\arraystretch}{1.08}
\caption{Component-wise ablation of \textsf{CSEncoder}. Each row compares removal of the specified signal with the full model.}
\label{tab:component_ablation}
\vspace{-3mm}
\resizebox{\columnwidth}{!}{%
\begin{tabular}{llcc}
\toprule
\textbf{Signal} & \textbf{Evaluation} & \textbf{Without} & \textbf{Full} \\
\midrule
Magnetic PE & Direction & 0.8055 & \textbf{0.8110} \\
Magnetic PE & Reversal & 0.8844 & \textbf{0.8993} \\
SPD & Path ($\geq 2$ hops) & 0.8411 & \textbf{0.8540} \\
IDF & Rare-token recall & 0.0394 & \textbf{0.0503} \\
\bottomrule
\end{tabular}%
}
\vspace{-4mm}
\end{table}

\vspace{-2mm}
\subsection{Ablation Study: Impact of Schema Context} \label{sec:ablation}

\begin{table}[t]
\centering
\scriptsize
\setlength{\tabcolsep}{5pt}
\renewcommand{\arraystretch}{1.08}
\caption{Cypher2Text ablation study on the Neo4j Text2Cypher dataset. We report lexical and semantic similarity metrics (BLEU-4, BERTScore), together with semantic correctness measured via \emph{LLM-as-Judge} accuracy and reported as \#correct with percentages in parentheses.}
\label{tab:cypher2text_kdd_style}
\resizebox{\columnwidth}{!}{%
\begin{tabular}{llccc}
\toprule
\textbf{Schema} & \textbf{Model} & \textbf{BLEU-4} & \textbf{BERTScore} & \textbf{LLM-as-Judge} \\
\midrule

\multirow{4}{*}{\textbf{No Schema}}
& CodeLLaMA (7B) & 0.4917 & 0.8756 & 4150 (85.87\%) \\
& Mistral (7B)   & 0.3413 & 0.8453 & 4201 (86.92\%) \\
& LLaMA (3.1-8B) & 0.4768 & 0.8767 & 4269 (88.33\%) \\
& GPT-4o-mini    & \textbf{0.5435} & \textbf{0.8988} & \textbf{4452 (92.12\%)} \\
\midrule

\multirow{4}{*}{\textbf{Full Schema}}
& CodeLLaMA (7B) & 0.4775 & 0.8737 & 4157 (86.01\%) \\
& Mistral (7B)   & 0.3178 & 0.8413 & 4182 (86.53\%) \\
& LLaMA (3.1-8B) & 0.4423 & 0.8680 & 4292 (88.81\%) \\
& GPT-4o-mini    & \textbf{0.5422} & \textbf{0.8984} & \textbf{4454 (92.16\%)} \\
\midrule

\multirow{4}{*}{\textbf{Pruned Schema}}
& CodeLLaMA (7B) & 0.4746 & 0.8722 & 4152 (85.91\%) \\
& Mistral (7B)   & 0.3110 & 0.8382 & 4162 (86.12\%) \\
& LLaMA (3.1-8B) & 0.4637 & 0.8733 & 4283 (88.62\%) \\
& GPT-4o-mini    & \textbf{0.5401} & \textbf{0.8983} & \textbf{4444 (91.95\%)} \\
\bottomrule
\end{tabular}%
}
\end{table}

\begin{table}[t]
\centering
\small
\setlength{\tabcolsep}{6pt}
\renewcommand{\arraystretch}{1.05}
\caption{Round-trip (Cypher $\rightarrow$ Text $\rightarrow$ Cypher) ablation study using Exact Match (EM) and Execution Accuracy (EA) on the Neo4j Text2Cypher dataset. EM and EA denominators are 4,833 and 2,471, respectively.}
\label{tab:text2cypher_final}
\vspace{-3mm}
\footnotesize
\begin{tabular}{lccc}
\toprule
& \textbf{Full Schema} & \textbf{No Schema} & \textbf{Pruned Schema} \\
\midrule
\multicolumn{4}{c}{\textbf{Exact Match (EM)}} \\
\midrule
CodeLLaMA (7B) & 233 (4.82\%) & 229 (4.74\%) & \textbf{235 (4.86\%)} \\
GPT-4o-mini & \textbf{281 (5.81\%)} & 277 (5.73\%) & 280 (5.79\%) \\
LLaMA (3.1-8B) & 234 (4.84\%) & \textbf{246 (5.09\%)} & 234 (4.84\%) \\
Mistral (7B) & 215 (4.45\%) & 226 (4.68\%) & \textbf{233 (4.82\%)} \\
\midrule
\multicolumn{4}{c}{\textbf{Execution Accuracy (EA)}} \\
\midrule
CodeLLaMA (7B) & 472 (19.10\%) & 482 (19.51\%) & \textbf{494 (19.99\%)} \\
GPT-4o-mini & 513 (20.76\%) & 518 (20.96\%) & \textbf{527 (21.33\%)} \\
LLaMA (3.1-8B) & 485 (19.63\%) & 499 (20.19\%) & \textbf{516 (20.88\%)} \\
Mistral (7B) & 471 (19.06\%) & \textbf{499 (20.19\%)} & 491 (19.87\%) \\
\bottomrule
\end{tabular}
\vspace{-5mm}
\end{table}

To assess how much schema information is needed for faithful natural language translation and round-trip evaluation, we run an ablation that isolates three levels of schema exposure. \textbf{No Schema} uses only Cypher syntax, \textbf{Pruned Schema} provides query‑relevant schema subgraph \cite{ozsoy2025enhancing}, and \textbf{Full Schema} supplies the entire schema.

In the round-trip evaluation (Table~\ref{tab:text2cypher_final}), Pruned Schema achieves the highest EM for CodeLLaMA and Mistral, while Full Schema and No Schema perform best for GPT-4o-mini and LLaMA, respectively. Pruned Schema yields the highest reported EA for three of the four LLMs, with Mistral favoring No Schema (20.19\% vs.\ 19.87\%). Pruned Schema can improve functional fidelity by retaining relevant metadata while limiting irrelevant context, although its benefits depend on the model and evaluation metric. Thus, schema conditioning is not uniformly beneficial, but pruning generally offers the strongest reported EA. Schema-free descriptions may better match the concise benchmark references, whereas schema conditioning can introduce explicit labels, relationships, and properties, reducing lexical similarity.

Table~\ref{tab:cypher2text_kdd_style} reports generation quality using $n$-gram metrics (BLEU) and semantic similarity (BERTScore). A counter-intuitive pattern emerges: the No Schema setting achieves the highest BLEU ($0.5435$) and BERTScore ($0.8988$), outperforming both Full and Pruned schema variants. One possible explanation is that the benchmark references are written in a conversational style and avoid explicit schema terminology (e.g., referring to \texttt{n.name} simply as ``name''). When schema information is provided, the model produces more precise, schema-aware phrasing (e.g., ``the `name' property of the `Person' node''), increasing lexical mismatch with the generic ground truth and consequently lowering BLEU and BERTScore. The effect of schema exposure on LLM-as-Judge accuracy varies across LLM backends.

To resolve ambiguity and measure functional fidelity, we apply our round-trip evaluation protocol, converting generated text back to Cypher and executing the result. Execution Accuracy complements lexical and semantic similarity metrics by evaluating execution agreement even when query syntax differs. As shown in Table~\ref{tab:text2cypher_final}, the Pruned Schema setting achieves the highest reported Execution Accuracy (21.33\%) with GPT-4o-mini, outperforming both No Schema and Full Schema. This suggests that retaining query-relevant schema elements can facilitate faithful query reconstruction.

\vspace{-1mm}
\subsection{Ablation Study: Impact of Reconstructor LLM on Round-Trip Evaluation}
To evaluate robustness to reconstructor choice, we fix the Cypher$\rightarrow$Text outputs generated using fine-tuned \textsf{CSEncoder}, fine-tuned RoBERTa, and BM25 with GPT-4o-mini and pruned schema, while varying the Text$\rightarrow$Cypher reconstructor across four LLMs. Table~\ref{tab:reconstructor_ablation} shows that \textsf{CSEncoder} achieves the highest reported EM across all reconstructors and the highest reported EA in three of four settings. With Gemini 2.5 Flash, \textsf{CSEncoder} achieves its largest EA improvement (0.93 percentage points) over the strongest baseline, alongside a 0.19 percentage-point EM gain. RoBERTa marginally exceeds \textsf{CSEncoder} in EA with Claude Sonnet 4.6 (16.27\% vs.\ 16.11\%). While GPT-4o-mini achieves the highest reconstruction performance overall (5.79\% EM and 21.33\% EA), \textsf{CSEncoder} maintains competitive performance across different reconstructor configurations.

\vspace{-2mm}

\begin{table}[t]
\vspace{-1mm}
\centering
\scriptsize
\setlength{\tabcolsep}{4pt}
\renewcommand{\arraystretch}{1.05}

\caption{Reconstructor LLM evaluation on Neo4j 2024v1 using fine-tuned \textsf{CSEncoder}, fine-tuned RoBERTa, and BM25. The Cypher$\rightarrow$Text stage uses GPT-4o-mini with pruned schema. EM and EA denominators are 4,833 and 2,471, respectively.}
\label{tab:reconstructor_ablation}
\vspace{-3mm}

\resizebox{\columnwidth}{!}{%
\begin{tabular}{lccc}
\toprule
& \textbf{CSEncoder} & \textbf{RoBERTa} & \textbf{BM25} \\
\midrule

\multicolumn{4}{c}{\textbf{Exact Match (EM)}} \\
\midrule
GPT-4o-mini
& \textbf{280 (5.79\%)}
& 266 (5.50\%)
& 259 (5.36\%) \\
Gemini 2.5 Flash
& \textbf{201 (4.16\%)}
& 180 (3.72\%)
& 192 (3.97\%) \\
Claude Sonnet 4.6
& \textbf{148 (3.06\%)}
& 136 (2.81\%)
& 135 (2.79\%) \\
GPT-5.4-mini
& \textbf{90 (1.86\%)}
& 88 (1.82\%)
& 81 (1.68\%) \\

\midrule
\multicolumn{4}{c}{\textbf{Execution Accuracy (EA)}} \\
\midrule
GPT-4o-mini
& \textbf{527 (21.33\%)}
& 515 (20.84\%)
& 505 (20.44\%) \\
Gemini 2.5 Flash
& \textbf{404 (16.35\%)}
& 374 (15.14\%)
& 381 (15.42\%) \\
Claude Sonnet 4.6
& 398 (16.11\%)
& \textbf{402 (16.27\%)}
& 358 (14.49\%) \\
GPT-5.4-mini
& \textbf{407 (16.47\%)}
& 402 (16.27\%)
& 370 (14.97\%) \\
\bottomrule
\vspace{-7mm}
\end{tabular}%
}
\end{table}

\vspace{-1mm}

\section{Conclusion}

We designed \textsf{CSEncoder}, a structure‑aware retrieval framework for Cypher2Text generation that translates Cypher’s graph-oriented semantics into faithful natural language explanations. By modeling Cypher’s directed and hierarchical structure through AST‑based topology, Magnetic Laplacian positional encodings, and IDF‑weighted attention, \textsf{CSEncoder} retrieves more structurally aligned exemplars for LLM‑based generation. Experiments across three benchmarks and multiple LLM backends show that improving Cypher$\rightarrow$Text quality yields consistent gains in round‑trip Cypher$\rightarrow$Text$\rightarrow$Cypher execution accuracy. These results establish Cypher2Text as a distinct and challenging task and position \textsf{CSEncoder} as a strong reference for future work on graph query understanding.

\begin{acks}
We thank Alfred Clemedtson, Borun Shi, and Makbule Gulcin Ozsoy, experts at Neo4j, for their valuable contributions to the human evaluation. Sriom Chakrabarti and Arijit Khan acknowledge support from the Novo Nordisk Foundation Grant (NNF22OC0072415).
\end{acks}

\bibliographystyle{ACM-Reference-Format}
\bibliography{references}


\appendix

\section{Methodology: Additional Details}

\subsection{Time Complexity of \textsf{CSEncoder}}
\label{sec:time_complexity}

We analyze the inference time complexity of a single
\textsf{CSEncoder} query encoding, where $L$ is the sequence
length, $N$ is the number of AST edges, and $H$ is the hidden
dimension. AST construction and token alignment cost
$O(L^2+N)$, while Magnetic Laplacian eigendecomposition
requires $O(L^3)$. The directed token graph contains at most
$O(L+N)$ edges, including sequential and AST-derived
hierarchical edges. Shortest-path distances are computed
using repeated single-source BFS, costing $O(L^2+LN)$.
Transformer encoding costs $O(L^2H+LH^2)$, assuming a fixed
number of layers. Other operations, including token
embedding, IDF bias construction, and pooling, have
lower-order costs. Thus, the overall complexity per query is:

\begin{equation}
\mathcal{O}\left(L^3+LN+L^2H+LH^2\right).
\end{equation}

The dominant costs arise from eigendecomposition,
shortest-path computation, and Transformer encoding.

\vspace{-3mm}
\subsection{Base Token and AST Encoding Details}
\label{app:base-encoding}

This component captures surface‑level semantics and keyword patterns by tokenizing the Cypher query into a sequence $\mathbf{t} = [t_1, t_2, \ldots, t_L]$, where 
$L$ is the sequence length. Tokenization is performed using rule-based regular expressions to identify Cypher keywords, operators, identifiers, literals, and punctuation \cite{francis2018cypher}.

Each token $t_i$ is mapped to a dense vector representation via a learnable token embedding matrix
$\mathbf{W}_{\text{emb}} \in \mathbb{R}^{V \times H}$, where $V$ is the vocabulary size and $H$ is the embedding dimension.
Formally, the embedding of token $t_i$ is given by
\begin{equation}
    \mathbf{e}_i = \mathbf{W}_{\text{emb}}[\text{id}(t_i)] \in \mathbb{R}^{H},
    \label{eq:seq_embedding}
\end{equation}
where $\text{id}(t_i)$ maps $t_i$ to its corresponding vocabulary index.

The resulting sequence of embeddings
$\mathbf{E} = [\mathbf{e}_1, \mathbf{e}_2, \ldots, \mathbf{e}_L] \in \mathbb{R}^{L \times H}$
serves as the base sequential representation capturing keyword usage and token-order information. The embedding matrix $\mathbf{W}_{\text{emb}}$ is randomly initialized and jointly optimized with the encoder through contrastive pretraining and hard-negative fine-tuning (Appendix~\ref{sec:training}).

\vspace{-2mm}
\subsection{Training \textsf{CSEncoder}}
\label{sec:training}
\textsf{CSEncoder} is trained in two stages using Cypher queries from the Neo4j 2024v1 training split, without natural-language supervision. First, self-supervised pretraining uses variable-renamed positive pairs and in-batch negatives with InfoNCE loss ($\tau=0.07$). Second, BM25 and \texttt{all-mpnet-base-v2} retrieve the top-50 candidates each for mining schema-compatible positives and hard negatives involving operator, direction, and path mismatches. The pretrained encoder is fine-tuned using weighted multi-positive, hard-negative InfoNCE ($\tau=0.07$), without in-batch negatives. Structural hard negatives receive higher weights and are oversampled. AdamW uses learning rates of $10^{-5}$ for standard parameters and $3\times10^{-5}$ for structural parameters.

\vspace{-2mm}
\subsection{Illustrative Example of Long-Range AST Dependencies}
\label{app:ast-example}

Consider the following Cypher query: 

\begin{quote} 

\small \texttt{MATCH (s:Supplier)-[:SUPPLIES]->(p:Product)}
\\ \texttt{WITH s, avg(p.unitPrice) AS avg\_price}
\\ \texttt{MATCH (s)-[:SUPPLIES]->(p2:Product)}
\\ \texttt{WHERE p2.unitPrice > avg\_price}
\\ \texttt{RETURN s, p2} 

\end{quote}

The query retrieves products priced above their supplier's average, requiring cross-clause dependencies involving \texttt{s} and \texttt{avg\_price}. Unlike sequence-only encoders, \textsf{CSEncoder} captures structural proximity through AST-derived and sequential edges, while Transformer self-attention models long-range interactions. Repeated variables remain distinct token nodes, without explicit definition-to-use edges.

\vspace{-3mm}
\subsection{Retrieval and Context-Construction Details}
\label{app:retrieval-details}

Let
$\mathcal{Q}_{\mathrm{train}}=\{(c_i,y_i)\}_{i=1}^{N}$
denote the training set, where $c_i$ is a Cypher query and $y_i$ is its
corresponding gold natural-language description. Given a target query
$q$, the objective is to retrieve a small set of structurally and
semantically similar examples for dynamic few-shot prompting.

\paragraph{Vectorized similarity computation.}
All training Cypher queries are embedded offline using the trained \textsf{CSEncoder}, producing L2-normalized vectors $\mathbf{z}_{c_i}\in\mathbb{R}^{d}$. These representations are stored in a persistent vector index. Because the embeddings are normalized, similarity between a training query $c_i$ and target query $q$ is computed using their dot product:

\vspace{-3mm}
\begin{equation}
s_i=\mathbf{z}_{c_i}^{\top}\mathbf{z}_{q}.
\label{eq:retrieval-similarity}
\end{equation}
\vspace{-6mm}

\paragraph{Cosine similarity-based retrieval.}
We compute cosine similarity between the target query and all training embeddings, selecting the $k$ most similar queries:

\vspace{-3mm}
\begin{equation}
\mathcal{I}_{k}
=
\operatorname{TopK}_{i=1,\ldots,N}
\left(s_i\right),
\label{eq:ann-topk}
\end{equation}
\vspace{-2mm}

\noindent where $k=5$ in all experiments. The resulting demonstration set is

\vspace{-3mm}
\begin{equation}
\mathcal{K}
=
\{(c_j,y_j)\mid j\in\mathcal{I}_{k}\}.
\label{eq:retrieved-set}
\end{equation}
\vspace{-6mm}

\paragraph{Dynamic context construction.}
The retrieved Cypher--text pairs in $\mathcal{K}$ are inserted into the
inference prompt as few-shot demonstrations. Depending on the
experimental configuration, the prompt additionally contains either
no schema, the full database schema, or a query-relevant pruned schema.
The target Cypher query is appended after the demonstrations as the
final input.

Retrieval is based on the hybrid structural-semantic representation produced by \textsf{CSEncoder}, rather than surface-level lexical similarity alone. Consequently, the selected examples tend to resemble
the target query in structural properties such as traversal depth, filtering logic, clause composition, and aggregation patterns. The complete generation prompt is provided in
Appendix~\ref{app:prompt-template}.

\subsection{Complete Cypher2Text Prompt Template}
\label{app:prompt-template}

The same instruction structure is used across all experimental configurations. Only the schema context and retrieved few-shot demonstrations vary according to the evaluated setting.

\begin{cypherpromptbox}
You are an expert graph data analyst who translates Cypher queries into natural language questions for non-technical stakeholders.

Carefully inspect each Cypher query and internally reason about:
- The graph pattern being matched, including nodes, labels, relationship types, and traversal direction
- Filters and predicates, including WHERE clauses, property constraints, and parameter usage
- Aggregations, grouping, ordering, and limiting, including COUNT, COLLECT, ORDER BY, LIMIT, SKIP, and DISTINCT
- The flow of data through MATCH, OPTIONAL MATCH, WITH, and RETURN clauses

Your task is to output a single, fluent natural language question that:
- Captures the exact intent of the target Cypher query
- Mentions critical entities and relationships when relevant
- Includes essential filters, joins, aggregations, sorting, and limits
- Reflects how results are grouped or scoped, such as "for each author", "top 5", or "overall count"
- Sounds like something a human business analyst would naturally ask

Important guardrails:
- DO NOT copy or assume any existing translations; only the Cypher syntax is provided.
- Think step by step internally, but output ONLY the final question.
- Do not output reasoning, bullet lists, or explanations.
- Stop immediately after producing the first well-formed question.

# Schema Context
# The evaluated setting uses Full Schema, Pruned Schema, or No Schema.

<SCHEMA_DEFINITION>

You are provided with structurally similar Cypher queries and their corresponding natural language translations. Use these examples to remain consistent with the graph structure and domain terminology.

Translate the final target query using this information.

# Few-shot Demonstrations (k = 5)

Cypher: <SHOT_1_CYPHER>
Natural Language: <SHOT_1_NL>

Cypher: <SHOT_2_CYPHER>
Natural Language: <SHOT_2_NL>

Cypher: <SHOT_3_CYPHER>
Natural Language: <SHOT_3_NL>

Cypher: <SHOT_4_CYPHER>
Natural Language: <SHOT_4_NL>

Cypher: <SHOT_5_CYPHER>
Natural Language: <SHOT_5_NL>

# Target Query

Cypher: <TARGET_CYPHER>
Natural Language:
\end{cypherpromptbox}

\balance
\section{Additional Experimental Results}

\subsection{Definition of Performance Metrics} 
\label{sec:metrics}

\noindent\textit{BERTScore.} Measures semantic similarity between generated and reference descriptions using contextual embeddings. We report average F1 across test instances.

\noindent\textit{BLEU-4.} Measures surface-level 4-gram overlap between generated and reference descriptions using smoothed sentence-level BLEU, averaged across test instances.

\noindent\textit{LLM-as-Judge Accuracy.} Measures semantic equivalence between generated and reference descriptions, reported as the fraction judged correct.

\noindent\textit{Exact Match (EM).} Measures the fraction of reconstructed Cypher queries exactly matching the originals after normalization.

\noindent\textit{Execution Accuracy (EA).} Measures the fraction of reconstructed queries producing identical results to the originals on Neo4j, accounting for ordering and canonicalization.

\subsection{Efficiency} 
\label{sec:runtime_results}

We report empirical running times in Table~\ref{tab:runtime_summary}, summarizing the practical cost of each stage in the Cypher2Text pipeline. Offline training requires approximately 28.77 minutes per epoch, while online Cypher2Text generation requires approximately 2.27 seconds per query, with LLM inference dominating the overall generation time.
Graph features are precomputed and cached before fine-tuning; the reported per-epoch training time excludes preprocessing and retrieval-index construction.

\vspace{-3mm}
\begin{table}[t]
\centering
\small
\setlength{\tabcolsep}{6pt}
\renewcommand{\arraystretch}{1.1}
\caption{Average running times of Cypher2Text components over the Cypher-Bench dataset.}
\label{tab:runtime_summary}
\footnotesize
\begin{tabular}{lcc}
\toprule
\textbf{Stage} & \textbf{Granularity} & \textbf{Avg. Time} \\
\midrule
\textsf{CSEncoder} training & per epoch & 1726.43 s \\
\textsf{CSEncoder} embedding generation & per query & 0.03 s \\
Top-$5$ exemplar retrieval & per query & 2.06 ms \\
Schema pruning & per query & 0.57 ms \\
LLM inference (GPT-4o-mini API) & per query & 2.24 s \\
\bottomrule
\end{tabular}
\end{table}

\medskip

\section{Related Work}
\label{sec:related}

\subsection{Text2SQL and SQL2Text}

Text2SQL has been extensively studied using benchmarks such as Spider \cite{yu2018spider}, SParC \cite{yu2019sparc}, and CoSQL \cite{yu2019cosql}, with approaches evolving from neural and grammar-based methods to LLM-based techniques \cite{li2014constructing,zhang2023sciencebenchmark,gao2023text}.

Conversely, SQL2Text focuses on generating natural-language explanations of SQL queries. Early methods employed Seq2Seq models \cite{bandyopadhyay2020natural} and templates \cite{fotso2024natural}, while recent RAG-based approaches \cite{al2025semantic,chakrabarti2025sql} retrieve structurally similar SQL queries to guide LLM generation.

\subsection{Text2Cypher and Text2SPARQL}

Early Text2Cypher approaches relied on Seq2Seq models such as T5 \cite{raffel2020exploring} and BART \cite{lewis2020bart}, fine-tuned for graph query generation \cite{kobeissi2021intent,guo2022spcql}. However, these methods struggled with complex graph traversals and unseen schemas \cite{kacupaj2021conversational}. Similarly, Text2SPARQL methods employed encoder-decoder architectures \cite{sorokin2018modeling} and schema-aware representations \cite{rony2022sgpt} for semantic parsing over RDF knowledge graphs but faced challenges with heterogeneous ontologies and generalization.

Recent LLM-based frameworks, including StructGPT \cite{jiang2023structgpt} and Graph-Toolformer \cite{zhang2023graph}, leverage in-context learning and structured reasoning, while benchmarks such as Text2Cypher \cite{ozsoy2025text2cypher} and Cypher-Bench \cite{feng2025cypherbench} support systematic evaluation. Graph query translation remains challenging due to complex schemas and directional relationships. Our structure-aware retrieval improves Cypher2Text semantic fidelity.

\end{document}